\documentclass[conference]{IEEEtran}
\IEEEoverridecommandlockouts
\usepackage{cite}
\usepackage{amsmath,amssymb,amsfonts}
\usepackage{algorithmic}
\usepackage{graphicx}
\usepackage{textcomp}
\usepackage{booktabs}
\usepackage{tabularx}
\usepackage{xcolor}
\usepackage{graphicx}
\usepackage{subcaption}

\makeatletter
\newcommand{\linebreakand}{%
  \end{@IEEEauthorhalign}
  \hfill\mbox{}\par
  \mbox{}\hfill\begin{@IEEEauthorhalign}
}
\makeatother

\def\BibTeX{{\rm B\kern-.05em{\sc i\kern-.025em b}\kern-.08em
    T\kern-.1667em\lower.7ex\hbox{E}\kern-.125emX}}
\begin{document}

\title{Mode-Adaptive PWM Strategy for Grid-Connected and Islanded Microgrid Inverters   \\
}

\author{
\IEEEauthorblockN{Adarsha Bohara, Pratik Pandey}
\IEEEauthorblockA{
\textit{Arizona State University}\\
Tempe, AZ 85281 USA\\
abohara1@asu.edu, ppande43@asu.edu }

\and

\IEEEauthorblockN{Bishal Rijal}
\IEEEauthorblockA{
\textit{University of South Carolina}\\
Columbia, SC, USA\\
brijal@email.sc.edu}

\and

\IEEEauthorblockN{Rohan Khatiwada}
\IEEEauthorblockA{
\textit{LSU New Orleans}\\
New Orleans, LA, USA\\
rkhatiw1@lsuneworleans.edu}
}

\maketitle

\begin{abstract}
This paper proposes a mode-adaptive pulse-width modulation strategy for a split DC-link inverter operating in grid-connected and islanded microgrids. Space-vector pulse-width modulation (SVPWM) is employed during grid-connected operation to exploit its improved DC-link voltage utilization, while sinusoidal pulse-width modulation (SPWM) is adopted following islanding to improve harmonic performance in a four-wire configuration with the DC-link midpoint providing the neutral connection. A switched PLECS model is used to evaluate the proposed strategy under balanced and unbalanced loading conditions. In grid-connected operation, SVPWM extends the linear current-regulation range from approximately 42 A to 74 A rms while maintaining current total harmonic distortion (THD) below 2\%. In islanded operation, SPWM reduces the current THD from more than 20\% with SVPWM to less than 4\% under both balanced and unbalanced loading. Simulation results further demonstrate successful simultaneous GFL-to-GFM and SVPWM-to-SPWM transition during islanding.
\end{abstract}

\begin{IEEEkeywords}
Grid-forming inverter, grid-following inverter, sinusoidal pulse-width modulation (SPWM), space-vector pulse-width modulation (SVPWM), microgrids.
\end{IEEEkeywords}

\section{Introduction}

The increasing penetration of renewable energy is transforming power systems from networks dominated by synchronous generation to systems with a growing share of inverter-based resources (IBRs). According to the International Renewable Energy Agency (IRENA), global renewable generation capacity reached approximately 5.15~TW by the end of 2025, accounting for about 49\% of total installed generation capacity worldwide \cite{irena2026renewable}. This transition has increased the importance of pulse-width modulation (PWM) inverters, which interface DC energy sources such as solar photovoltaics and battery storage with the AC grid and regulate their electrical interaction with the power system \cite{holmes2003pwm}.

Microgrids represent an important application of IBRs in which the transition between grid-connected and islanded operation must be explicitly considered. By integrating distributed energy resources (DERs) and local loads within a defined electrical boundary, a microgrid can normally operate in coordination with the utility grid while retaining the capability to operate autonomously following intentional or unintentional islanding \cite{lasseter2002microgrids}, \cite{lasseter2004microgrid}. Consequently, the control requirements of the interfacing IBRs change significantly depending on whether the utility grid is present.

During grid-connected operation, an inverter is normally operated in grid-following (GFL) mode, where it behaves as a controlled current source. The inverter synchronizes with the grid, typically using a phase-locked loop (PLL), and regulates the current exchanged with the grid according to the commanded active and reactive power \cite{blaabjerg2006overview}. In a three-phase four-wire microgrid, the neutral required by single-phase and unbalanced local loads can be provided from the grounded star point of the grid-side transformer. The inverter can therefore remain connected to the AC system through three phase conductors without using its DC-link midpoint as a neutral.

Following islanding, however, the utility grid and its transformer are disconnected from the microgrid, removing both the external voltage and frequency reference and the grid-provided neutral connection. The inverter must therefore operate in grid-forming (GFM) mode, where it establishes the AC voltage magnitude and frequency based on internally generated references and its control law \cite{kroposki2017renewable}. At the same time, an alternative neutral path is required to continue supplying phase-to-neutral and unbalanced loads. In the investigated topology, this neutral is established by connecting the load neutral to the midpoint of the split DC-link.

In addition, inverter performance depends on the PWM technique used to generate the switching signals for semiconductor switches. sinusoidal pulse-width modulation (SPWM) and space-vector pulse-width modulation (SVPWM) are two widely used techniques for three-phase voltage-source inverters (VSIs). SPWM offers a simple phase-based implementation, whereas SVPWM provides improved utilization of the available DC-link voltage and extends the linear fundamental voltage range of the inverter \cite{holmes2003pwm, ieee1547}. 

Since a microgrid inverter may be required to operate under both grid-connected and islanded conditions, the choice of modulation
technique should account for the requirements of each operating mode \cite{rocabert2012control}. During grid-connected operation,
improved DC-link voltage utilization provides additional voltage headroom for grid-current regulation
\cite{liang2009increasing}. Following islanding, the inverter considered here must establish the local voltage and frequency while supplying loads through a four-wire configuration \cite{rocabert2012control,dai2008three}. In this configuration, modulation and control should maintain output-voltage quality under unbalanced and nonlinear loading conditions \cite{dai2008three}.

This paper investigates a mode-dependent modulation strategy for a three-phase split DC-link inverter capable of grid-connected and islanded operation. The remainder of this paper is organized as follows. Section~II presents the system configuration, operating principle, and mathematical formulation of the modulation techniques. Section~III presents the simulation results and comparative analysis under grid-connected and islanded operating conditions. Finally, Section~IV concludes the paper.

\begin{figure}[t]
    \centering
    \includegraphics[width=\linewidth]{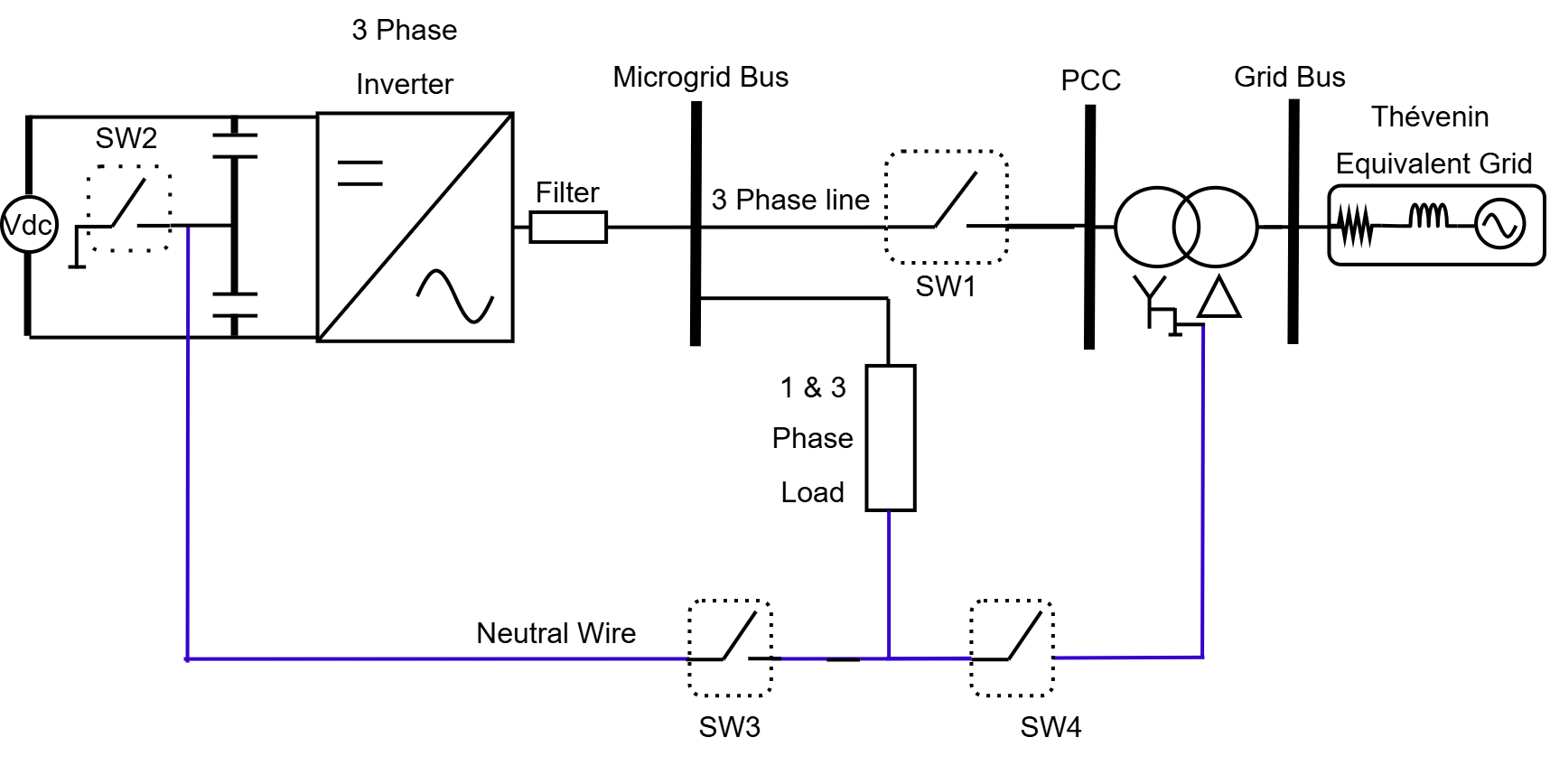}
    \caption{System configuration of the proposed mode-adaptive methodology}
    \label{fig:system_configuration}
\end{figure}

\section{Methodology}
\label{sec:methodology}

\subsection{System Configuration and Operating Principle}

Fig.~\ref{fig:system_configuration} illustrates a typical inverter
supplying local loads and connected to an external utility grid.
The external network is represented by a Th\'evenin voltage source
behind an impedance. The inverter supplies the microgrid bus
through a filter, whereas the transformer interfaces the microgrid
with the grid bus through the point of common coupling (PCC).
The local loads primarily comprise three-phase and single-phase
loads. Single-phase loads require a neutral connection, whereas
the utility grid is typically connected through three-phase power
lines. Consequently, the inverter operates in a three-wire
configuration during grid-connected operation. However, during
islanded operation, the local loads still require a neutral
connection. Because the transformer is disconnected, the load
neutral becomes floating and cannot provide the required neutral
connection. Additionally, during islanded operation, the inverter
must independently establish the voltage and frequency.

Let $v_+$ and $v_-$ denote the upper and lower capacitor voltages, respectively. The total dc voltage and midpoint imbalance are
\begin{equation}
 V_{\mathrm{dc}}=v_++v_-,
 \qquad \Delta v_{\mathrm{dc}}=v_+-v_-.
 \label{eq:method_dc}
\end{equation}

The following subsections describe two pulse-width modulation techniques and compare their performance under different grid conditions.

\subsection{Sinusoidal pulse-width Modulation}

SPWM generates the switching signals by comparing three
sinusoidal reference signals with a high-frequency triangular
carrier. Under balanced conditions, the voltage references
obtained from the inverter controller are expressed as
\begin{equation}
    u_k^*=\widehat{U}\cos(\psi-\phi_k),
\end{equation}
where $\widehat{U}$ is the reference phase-voltage peak,
$\psi$ is the electrical angle, and
$(\phi_a,\phi_b,\phi_c)=(0,2\pi/3,-2\pi/3)$.
The upper switch of each phase is activated when its
modulating signal exceeds the carrier, while the lower
switch receives the complementary command with dead time.

For a balanced DC-link, the modulation index and
corresponding duty ratio are
\begin{equation}
    m=\frac{2\widehat{U}}{V_{\mathrm{dc}}},
    \qquad
    d_k=\frac{1}{2}
    \left[1+m\cos(\psi-\phi_k)\right].
\end{equation}
Neglecting switching nonidealities, the fundamental
phase-voltage component is
\begin{equation}
    u_{k,1}(t)=
    m\frac{V_{\mathrm{dc}}}{2}
    \cos(\psi-\phi_k).
    \label{eq:spwm_fundamental}
\end{equation}
Linear modulation requires $0\leq m\leq1$. Therefore,
the maximum fundamental phase-voltage peak is
\begin{equation}
    \widehat{U}_{\max}^{\mathrm{SPWM}}
    =\frac{V_{\mathrm{dc}}}{2}.
    \label{eq:spwm_maximum}
\end{equation}
Increasing $m$ beyond unity introduces overmodulation
and low-order voltage harmonics \cite{mirafzal2022power}.

\subsection{Space-Vector pulse-width Modulation}

SVPWM represents the three-phase voltage references as
a rotating vector in the stationary $\alpha\beta$ frame:
\begin{equation}
    \boldsymbol{u}_{\mathrm{ref}}^*
    =u_\alpha^*+ju_\beta^*
    =\widehat{U}e^{j\psi}.
\end{equation}
A two-level inverter provides six active voltage vectors
and two zero vectors. The active vectors divide the
voltage-vector plane into six sectors, each spanning
$60^\circ$. Within each switching period, the reference
is synthesized using the two adjacent active vectors
and the zero vectors.

Let $\theta$ denote the reference-vector angle measured
from the beginning of its sector, such that
$0\leq\theta\leq\pi/3$. The application times of the
adjacent active vectors are
\begin{align}
    T_1
    &=\frac{\sqrt{3}\widehat{U}}{V_{\mathrm{dc}}}
      T_s\sin\left(\frac{\pi}{3}-\theta\right),\\
    T_2
    &=\frac{\sqrt{3}\widehat{U}}{V_{\mathrm{dc}}}
      T_s\sin\theta,
\end{align}
where $T_s$ is the switching period. The remaining time
is allocated to the zero vectors:
\begin{equation}
    T_0=T_s-T_1-T_2.
\end{equation}
These durations are arranged symmetrically to generate
the phase switching signals. The sector angle repeats
every $60^\circ$ as the reference vector completes
its electrical cycle.

Using the same modulation-index definition as SPWM,
the total active-vector
duration becomes
\begin{equation}
    T_1+T_2
    =
    \frac{\sqrt{3}}{2}mT_s
    \cos\left(\theta-\frac{\pi}{6}\right).
\end{equation}
The condition $T_0\geq0$ must hold throughout every
sector, with the most restrictive point occurring at
$\theta=\pi/6$. Consequently, the fundamental phase-voltage peak is
\begin{equation}
    \widehat{U}^{\mathrm{SVPWM}}
    =m\frac{V_{\mathrm{dc}}}{2},
    \qquad
    \widehat{U}_{\max}^{\mathrm{SVPWM}}
    =\frac{V_{\mathrm{dc}}}{\sqrt{3}}.
    \label{eq:svpwm_maximum}
\end{equation}
The $60^\circ$ interval defines the sector geometry;
the maximum linear output is determined by the
available vector application times.

Comparing \eqref{eq:spwm_maximum} and
\eqref{eq:svpwm_maximum}, the improvement in maximum
linear voltage utilization is
\begin{equation}
    \frac{\widehat{U}_{\max}^{\mathrm{SVPWM}}}
         {\widehat{U}_{\max}^{\mathrm{SPWM}}}
    =
    \frac{2}{\sqrt{3}}
    \approx1.1547.
\end{equation}

\begin{figure}[t]
    \centering
    \includegraphics[width=\linewidth]{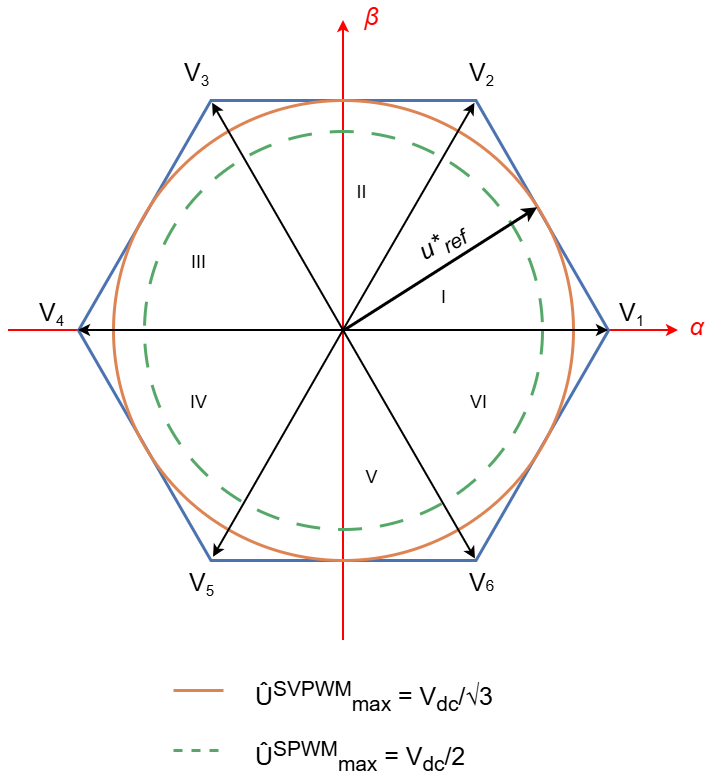}
    \caption{Comparison of the linear voltage utilization limits of SPWM and SVPWM in the \(\alpha\beta\) reference frame.}
    \label{fig:Comp}
\end{figure}

The improved voltage utilization of SVPWM is illustrated in Fig.~\ref{fig:Comp}. The larger linear operating range provides approximately 15.5\% greater voltage capability than SPWM for the same DC-link voltage.

\subsection{Coordination of GFL/GFM Control and PWM Selection}

The approximately $15.5\%$ increase in maximum linear
voltage capability offered by SVPWM provides additional
headroom for grid-current regulation at a given DC-link
voltage. This benefit can be utilized during grid-connected
operation, when the transformer provides the neutral
connection required by local single-phase loads.
The inverter can therefore operate in a three-wire
configuration with its DC-link midpoint disconnected
from the load neutral.

During islanded operation, disconnection of the transformer
removes this neutral connection. To continue supplying
phase-to-neutral single-phase loads, the load neutral is
connected to the split-dc-link midpoint. If conventional
three-wire SVPWM is applied unchanged in this configuration,
its injected common-mode component can appear in the
phase-to-neutral voltages and drive zero-sequence harmonic
currents \cite{shayestehfard2015modified}. Although this component cancels
from line-to-line voltages, it can affect the voltage
quality experienced by phase-to-neutral loads.

SPWM is therefore selected for the neutral-connected
island configuration. Unlike conventional three-wire
SVPWM, it does not add the common-mode reference used
to extend the linear modulation range. The split-link
midpoint provides the physical neutral-current return,
while phase-based SPWM synthesizes the voltage commands
required to supply the loads. The resulting neutral
current can produce capacitor-voltage ripple and
imbalance, which must be considered in the split-link
design \cite{zhong2006}.

Based on these requirements, the proposed method
coordinates the PWM strategy and neutral connection
as summarized in Table~\ref{tab:operating_modes}.
SVPWM is used during grid-connected operation to
utilize the available dc voltage more effectively,
whereas SPWM is used during islanded operation to
support the selected four-wire configuration.
The islanded inverter must also establish the local
voltage and frequency. If it previously operates
under GFL control, it transitions to GFM control
upon islanding. If it already operates under GFM
control, that control mode is retained while the
PWM strategy and neutral connection are adapted.

\begin{table}[t]
\centering
\caption{Operating Modes of the Proposed Inverter}
\label{tab:operating_modes}
\scriptsize
\renewcommand{\arraystretch}{1.25}
\setlength{\tabcolsep}{2.5pt}

\begin{tabularx}{\columnwidth}{
    @{}p{1.05cm} X c c X@{}
}
\toprule
\textbf{Operating mode} &
\textbf{Neutral connection} &
\textbf{Control} &
\textbf{PWM} &
\textbf{Intended benefit} \\
\midrule

Grid connected &
Inverter midpoint disconnected;
transformer provides load neutral. &
\shortstack{GFL or\\GFM} &
SVPWM &
Greater voltage headroom for grid-current regulation. \\

\midrule

Islanded &
Load neutral connected to the
split-dc-link midpoint. &
GFM &
SPWM &
Neutral-current return and regulated
phase-to-neutral load voltages. \\

\bottomrule
\end{tabularx}
\end{table}

\subsection{Simulation-Based Assessment}

The proposed approach is evaluated using a switched PLECS model under three operating conditions. First, grid-connected operation is assessed by comparing the linear operating range and current harmonic performance of SPWM and SVPWM. Second, islanded operation is evaluated under balanced and unbalanced loading conditions, with emphasis on load-current harmonic distortion. Finally, a grid-to-island transition is simulated to evaluate the proposed mode-dependent strategy, in which the inverter transitions from GFL operation with SVPWM to GFM operation with SPWM. A comparison case in which SVPWM is retained following islanding is also considered to demonstrate the effect of modulation switching on post-islanding current quality. The inverter parameters, DC-link voltage, filter, switching frequency, and load configuration are maintained consistently between the modulation cases.

\section{Simulation and Discussion}
\label{sec:simulation}

A test system was developed in PLECS to evaluate the performance of SPWM and SVPWM under grid-connected and islanded operating conditions. The system consists of a three-phase, two-level inverter connected to a 480 V L--L, 60 Hz system. The utility grid is represented by a three-phase Th\'evenin equivalent consisting of an ideal 480 V L--L voltage source behind a 0.5 mH series inductance per phase. The DC-link is formed by two series-connected 400 V capacitors, providing a total DC-link voltage of 800 V. A balanced 12 kW, three-phase local load is connected at the PCC. During grid-connected operation, part of the inverter output supplies the local load, while the remaining power is exported to the utility grid. Following islanding, the inverter supplies the entire local load.

\subsection{Grid-Connected Mode}
During grid-connected operation, the inverter was operated in GFL mode, with the grid establishing the voltage and frequency and the inverter regulating the injected current as commanded. The neutral for the local load comes from the star connection of the transformer, as shown in Fig.~\ref {fig:system_configuration}. Both SPWM and SVPWM maintained satisfactory current tracking within their respective linear modulation regions, with the grid-current total harmonic distortion (THD) remaining below 2\% for all tested operating points. However, with the same 800 V DC-link voltage, SPWM reached its linear modulation limit at approximately 42~A rms phase current, whereas SVPWM maintained linear operation up to approximately 74~A rms. This extended operating range is attributed to the improved DC-link voltage utilization of SVPWM, which provides greater voltage headroom for grid-current control.

\subsection{Islanded Operation}
During islanded operation, the inverter was operated in GFM mode, establishing the PCC voltage at 480~V L--L and the frequency at 60~Hz while supplying the 12 kW local load. To support the three-phase four-wire distribution system, the midpoint of the split DC-link capacitors is used as the neutral connection as shown in Fig.~\ref{fig:system_configuration}. A significant difference in current harmonic performance was observed between the two modulation techniques. The load-current THD was approximately 25\% with SVPWM, compared with only 3.9\% with SPWM. 

The comparison was further extended to an unbalanced loading condition, with phase currents of approximately 34~A, 17~A, and 14~A in phases A, B, and C, respectively. SPWM maintained stable operation with a current THD of approximately 2\%, while the current THD with SVPWM remained above 20\%. These results indicate that SPWM provides substantially better current harmonic performance than SVPWM for the investigated four-wire islanded configuration under balanced and unbalanced loading conditions.

\subsection{Mode-Dependent Modulation Strategy}

\begin{figure}[t]
    \centering
    \includegraphics[width=\linewidth]{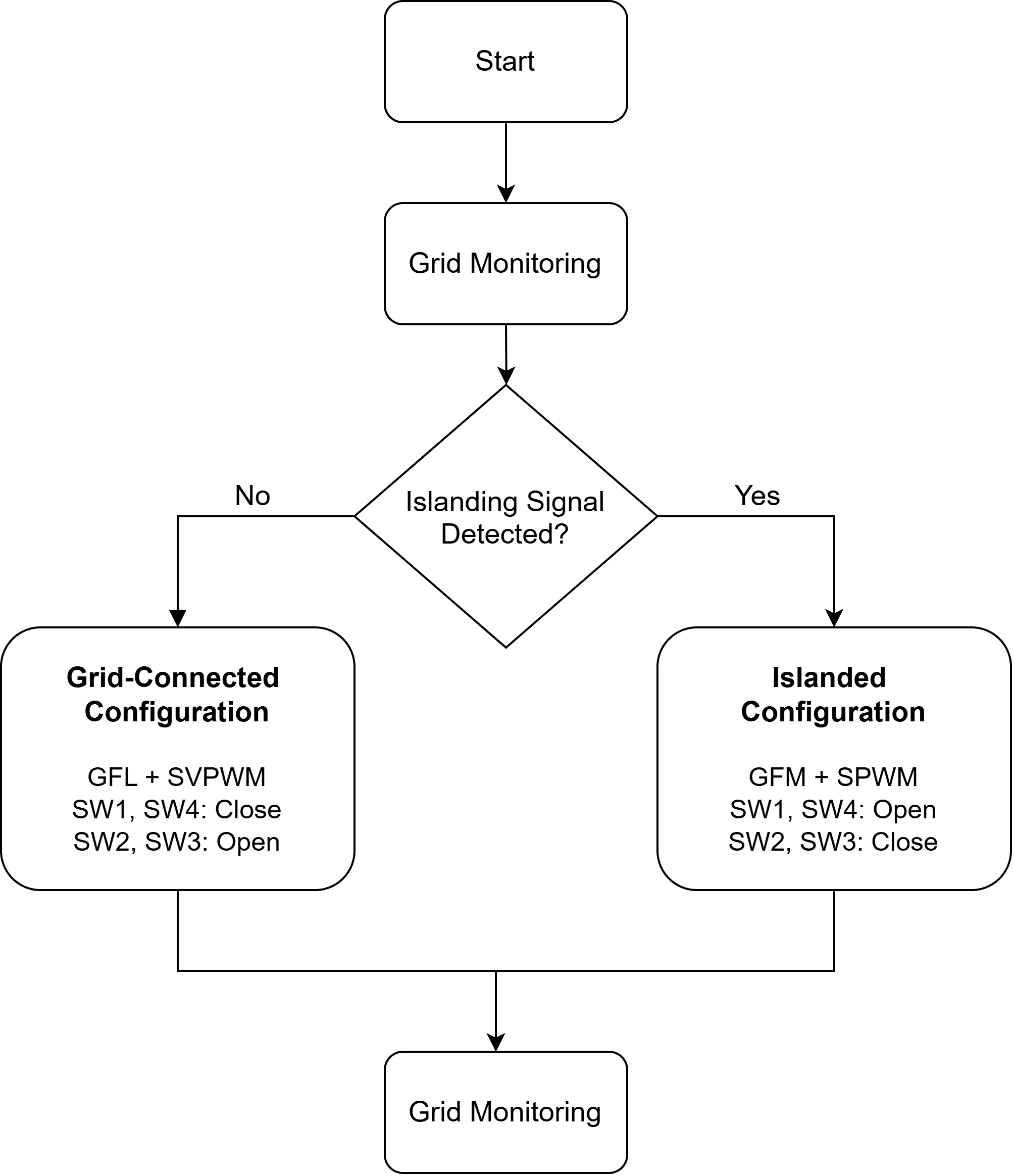}
    \caption{Proposed mode-dependent control and modulation selection strategy.}
    \label{fig:Flowchart}
\end{figure}

Based on the preceding results, a mode-dependent modulation strategy is proposed, as illustrated in Fig.~\ref{fig:Flowchart}. SVPWM is employed during grid-connected operation to utilize its greater voltage margin, whereas SPWM is selected following islanding to achieve improved harmonic performance. Upon islanding detection, the control simultaneously transitions from GFL to GFM operation and switches the modulation technique from SVPWM to SPWM.

\begin{figure}[t]
    \centering

    \begin{subfigure}{\columnwidth}
        \centering
        \includegraphics[width=\columnwidth]{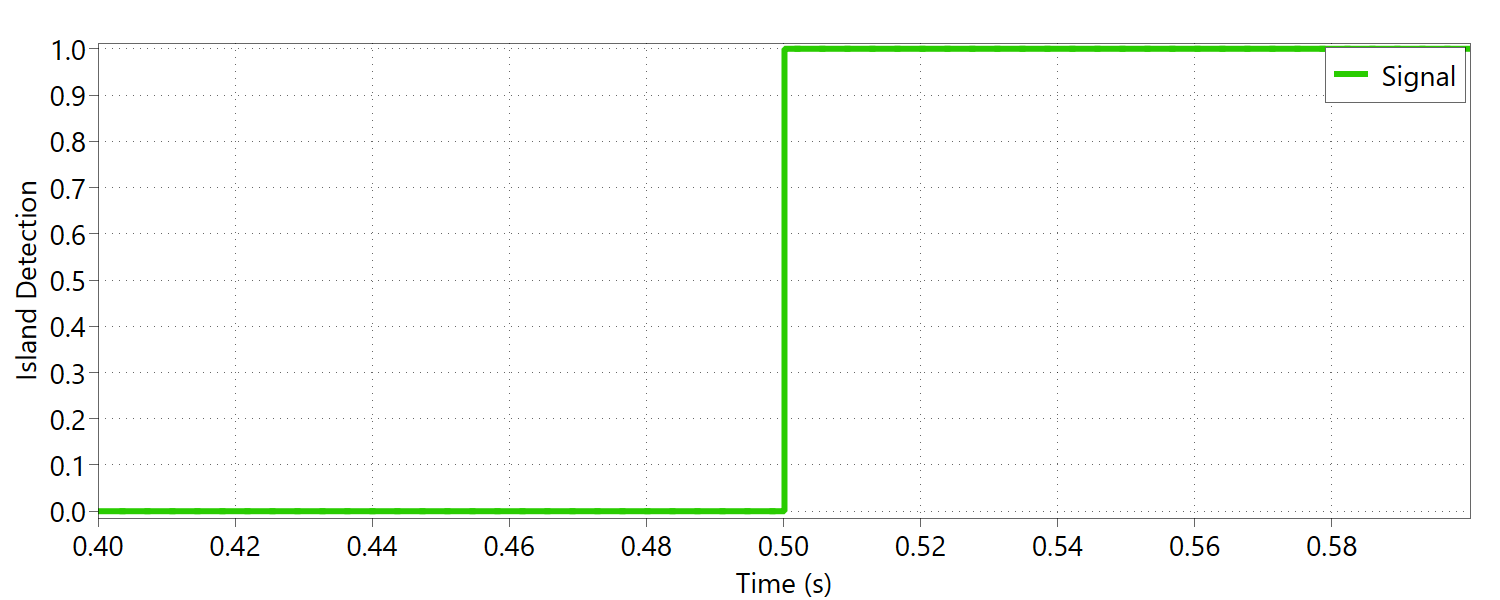}
        \caption{}
        \label{fig:detection}
    \end{subfigure}

    \vspace{1mm}

    \begin{subfigure}{\columnwidth}
        \centering
        \includegraphics[width=\columnwidth]{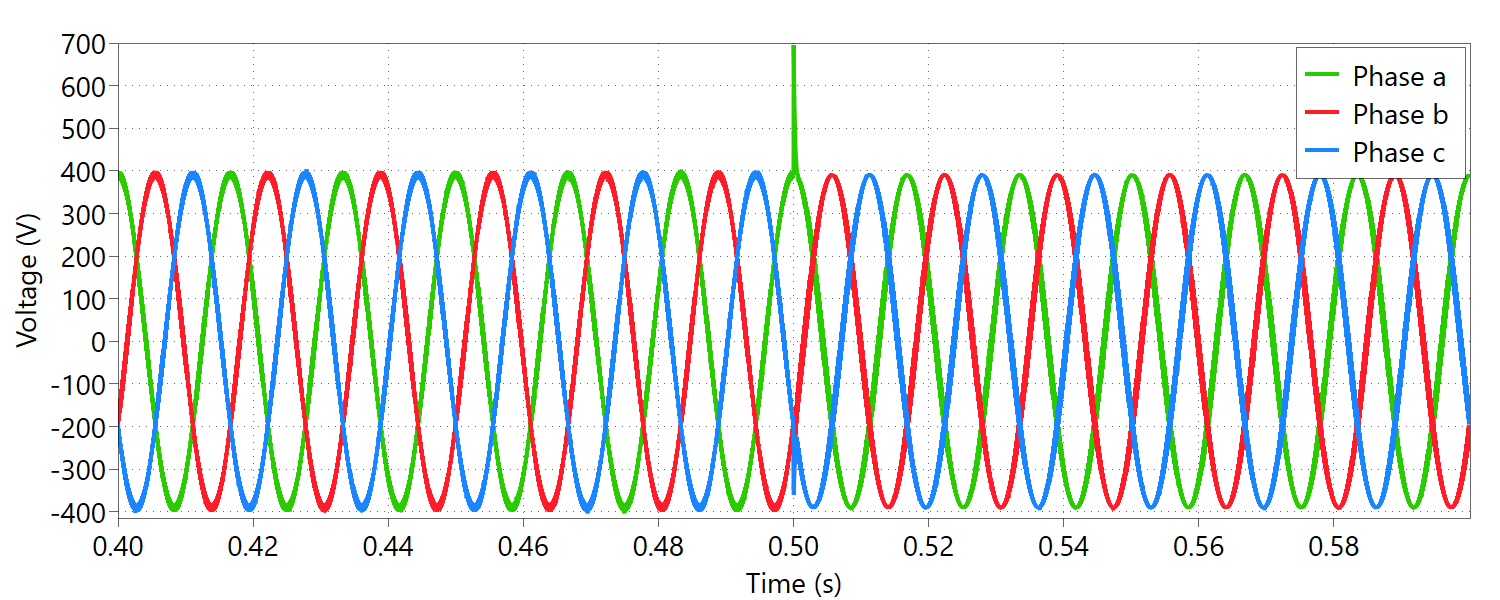}
        \caption{}
        \label{fig:transition_voltage}
    \end{subfigure}

    \vspace{1mm}

    \begin{subfigure}{\columnwidth}
        \centering
        \includegraphics[width=\columnwidth]{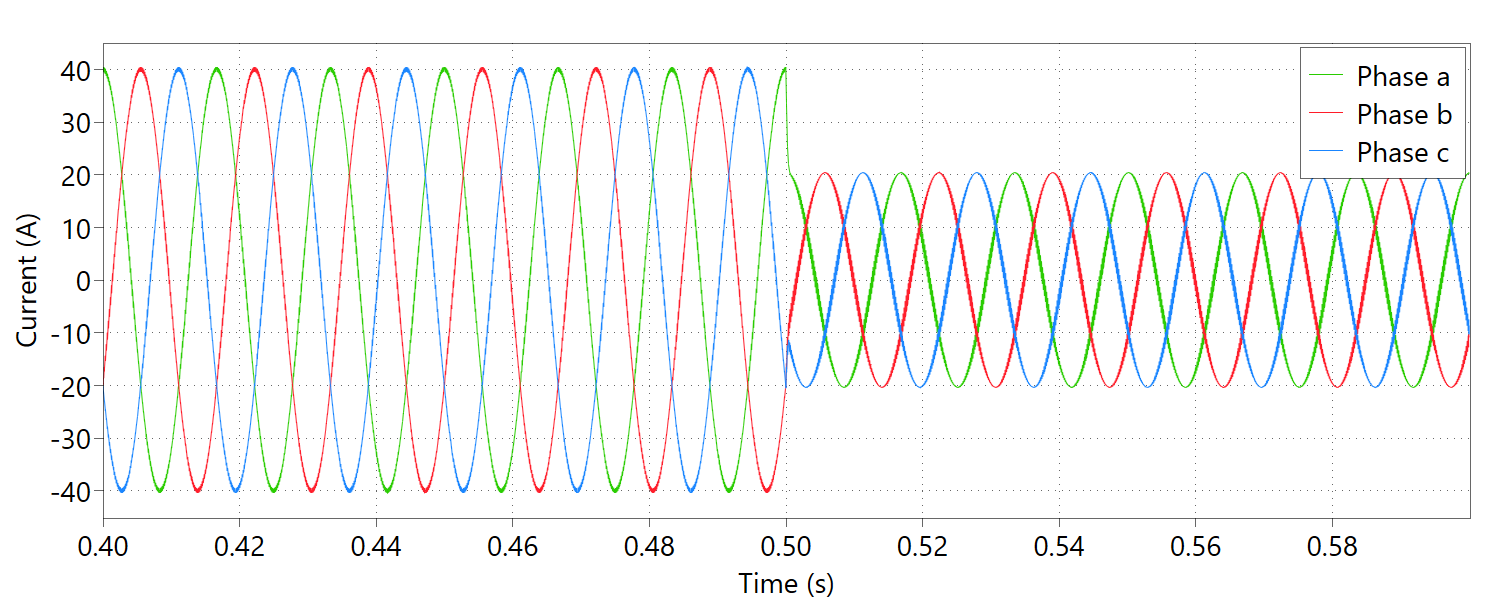}
        \caption{}
        \label{fig:transition_current}
    \end{subfigure}

    \vspace{1mm}

    \begin{subfigure}{\columnwidth}
        \centering
        \includegraphics[width=\columnwidth]{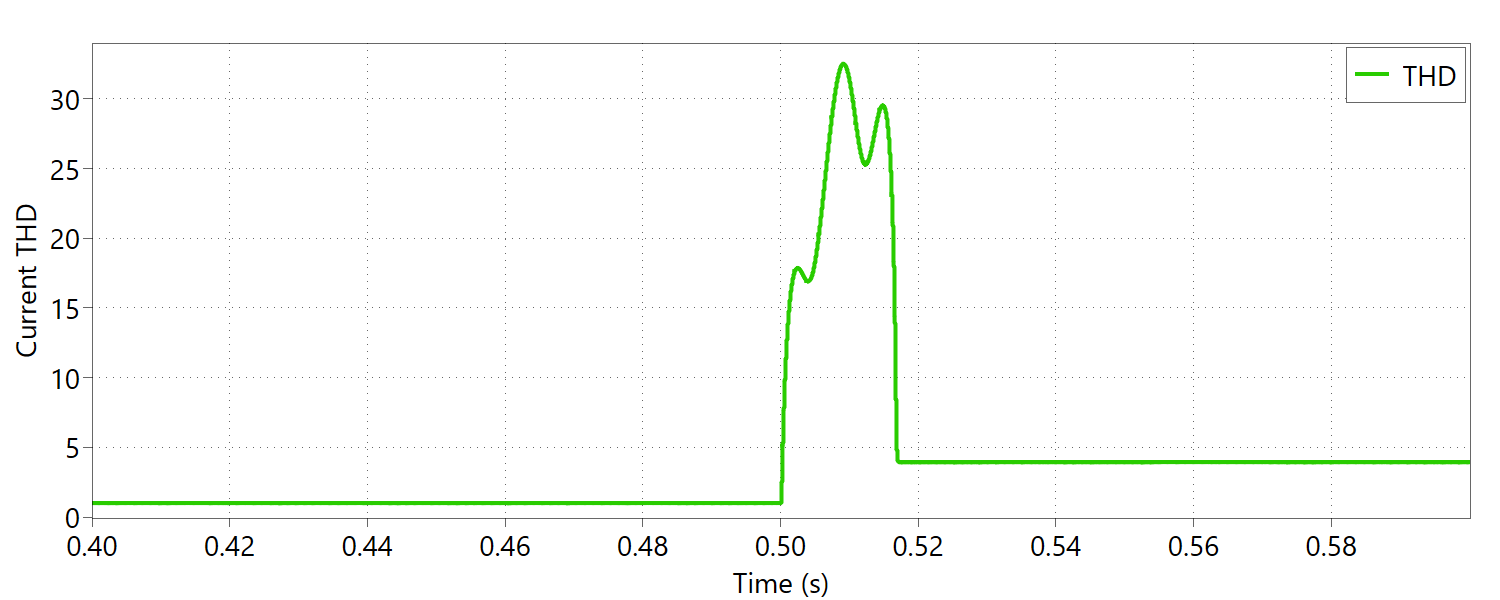}
        \caption{}
        \label{fig:transition_thd}
    \end{subfigure}

    \caption{Dynamic response of the proposed mode-dependent modulation strategy during the grid-to-island transition: 
    (a) islanding detection, 
    (b) PCC voltage, 
    (c) current, and 
    (d) current THD.}
    \label{fig:islanding_transition}
\end{figure}

In the representative simulation, the inverter initially operates in grid-connected mode using GFL control and SVPWM, generating approximately 28~A rms phase current. Of this, approximately 14.4~A supplies the local load, while the remaining current is exported to the utility grid. At $t=0.5$~s, islanding is detected and the grid is disconnected. Following the mode-selection logic in Fig.~\ref{fig:Flowchart}, the inverter transitions from GFL to GFM control and simultaneously switches from SVPWM to SPWM. Fig.~\ref{fig:islanding_transition} shows the dynamic response from 0.4 to 0.6~s. A short-duration current distortion and corresponding THD spike occur during the switching transient; however, the current waveform rapidly recovers, and the THD settles to approximately 4\% in islanded operation while the PCC voltage remains regulated.

\begin{figure}[!t]
    \centering

    \begin{subfigure}{\columnwidth}
        \centering
        \includegraphics[width=\columnwidth]{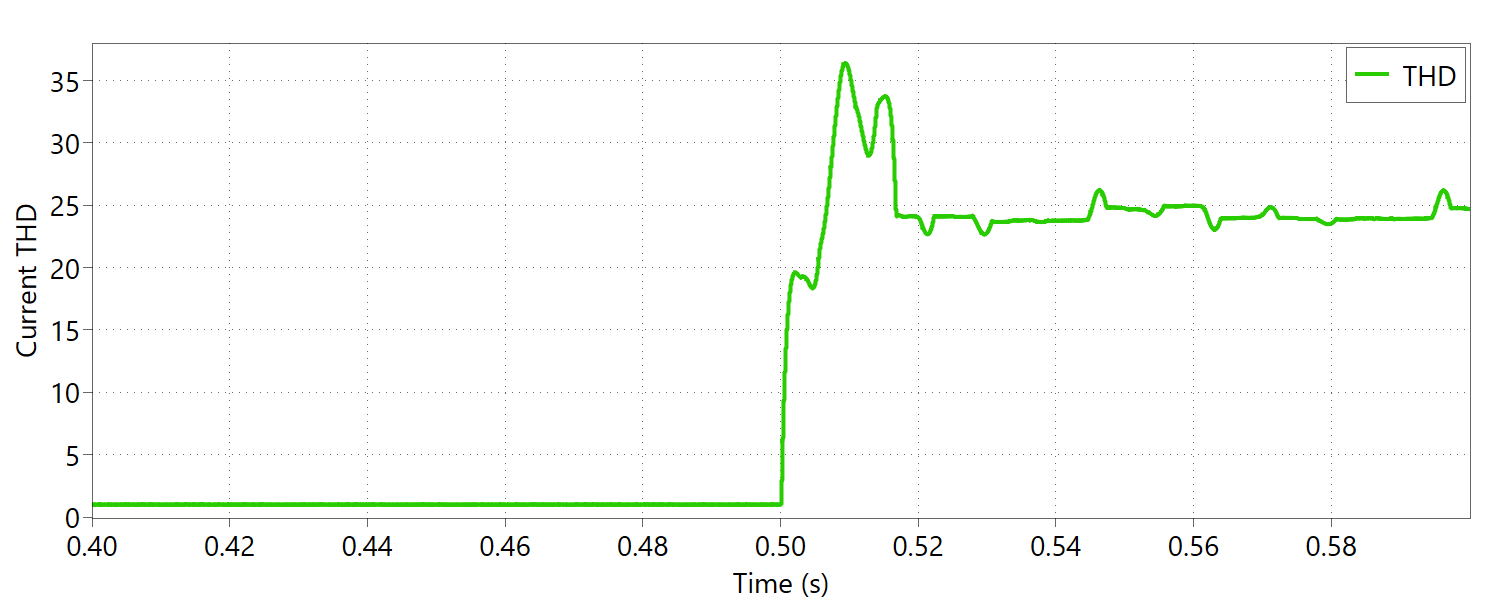}
        \caption{}
        \label{fig:THD1}
    \end{subfigure}

    \vspace{1mm}

    \begin{subfigure}{\columnwidth}
        \centering
        \includegraphics[width=\columnwidth]{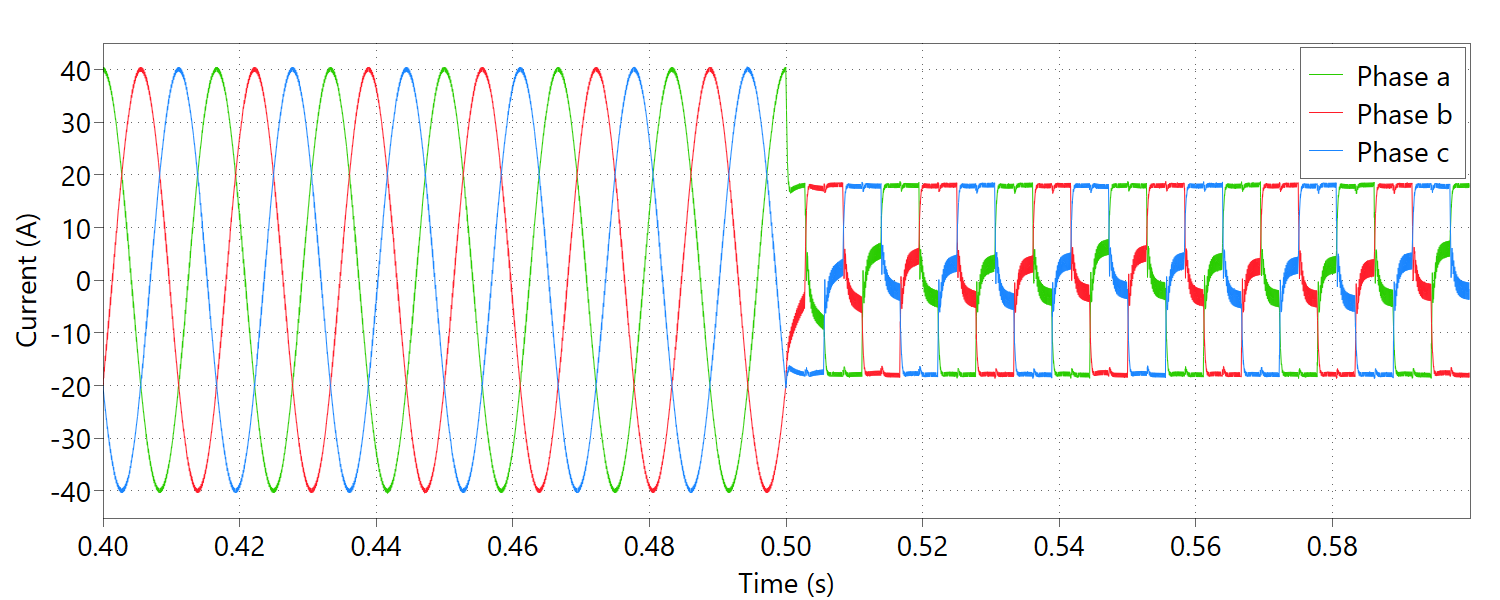}
        \caption{}
        \label{fig:transition_current1}
    \end{subfigure}

    \caption{Grid-to-island transition with SVPWM retained in islanded operation: (a) current THD and (b) three-phase inverter current.}
    \label{fig:islanding_transition1}
\end{figure}

To demonstrate the benefit of the proposed modulation-selection strategy, the same grid-to-island transition was repeated while retaining SVPWM after islanding. As shown in Fig. ~\ref{fig:islanding_transition1}, the inverter current remains significantly distorted following the transition, with the steady-state current THD exceeding 20\%. This demonstrates that simultaneous transition from SVPWM to SPWM is necessary to maintain low current distortion.

\section{Conclusion}
This paper investigated a mode-adaptive PWM strategy for a split DC-link inverter operating under grid-connected and islanded microgrid conditions. The results demonstrate that SVPWM is advantageous during grid-connected operation because of its improved DC-link voltage utilization and increased voltage margin for current regulation. Following islanding, SPWM provides significantly better harmonic performance when the split DC-link midpoint is used as the neutral connection for three-phase four-wire operation. Based on these complementary characteristics, the proposed strategy coordinates the transition from SVPWM to SPWM with the change from GFL to GFM control during islanding. Simulation results confirm that the proposed approach maintains voltage regulation and low current distortion following the transition, demonstrating the benefit of adapting the modulation strategy to the inverter operating mode.

\bibliographystyle{IEEEtran}
\bibliography{references}

@report{irena2026renewable,
  author      = {{International Renewable Energy Agency (IRENA)}},
  title       = {Renewable Capacity Statistics 2026},
  institution = {International Renewable Energy Agency},
  address     = {Abu Dhabi, UAE},
  year        = {2026}
}

@book{holmes2003pwm,
  author    = {D. Grahame Holmes and Thomas A. Lipo},
  title     = {Pulse Width Modulation for Power Converters:
               Principles and Practice},
  publisher = {Wiley-IEEE Press},
  address   = {Hoboken, NJ, USA},
  year      = {2003}
}

@inproceedings{lasseter2002microgrids,
  author    = {Robert H. Lasseter},
  title     = {MicroGrids},
  booktitle = {Proceedings of the IEEE Power Engineering Society
               Winter Meeting},
  volume    = {1},
  pages     = {305--308},
  year      = {2002}
}

@inproceedings{lasseter2004microgrid,
  author    = {Robert H. Lasseter and Paolo Paigi},
  title     = {Microgrid: A Conceptual Solution},
  booktitle = {Proceedings of the IEEE 35th Annual Power Electronics
               Specialists Conference},
  volume    = {6},
  pages     = {4285--4290},
  year      = {2004}
}

@article{blaabjerg2006overview,
  author  = {Frede Blaabjerg and Remus Teodorescu and
             Marco Liserre and Adrian V. Timbus},
  title   = {Overview of Control and Grid Synchronization for
             Distributed Power Generation Systems},
  journal = {IEEE Transactions on Industrial Electronics},
  volume  = {53},
  number  = {5},
  pages   = {1398--1409},
  month   = {Oct.},
  year    = {2006},
  doi     = {10.1109/TIE.2006.881997}
}

@article{kroposki2017renewable,
  author  = {Benjamin Kroposki and Brian Johnson and
             Yingchen Zhang and Vahan Gevorgian and
             Paul Denholm and Bri-Mathias Hodge and
             Bryan Hannegan},
  title   = {Achieving a 100\% Renewable Grid:
             Operating Electric Power Systems with Extremely
             High Levels of Variable Renewable Energy},
  journal = {IEEE Power and Energy Magazine},
  volume  = {15},
  number  = {2},
  pages   = {61--73},
  month   = {Mar./Apr.},
  year    = {2017}
}

@techreport{ieee1547,
  title       = {{IEEE Standard for Interconnection and
                 Interoperability of Distributed Energy Resources
                 with Associated Electric Power Systems Interfaces}},
  institution = {IEEE},
  number      = {IEEE Std 1547-2018},
  year        = {2018}
}

@book{mirafzal2022power,
  author    = {Behrooz Mirafzal},
  title     = {Power Electronics in Energy Conversion Systems},
  edition   = {1},
  publisher = {McGraw Hill},
  year      = {2022},
  isbn      = {9781260463804}
}

@ARTICLE{zhong2006,
  author={Zhong, Q.-C. and Liang, J. and Weiss, G. and Feng, C.M. and Green, T.C.},
  journal={IEEE Transactions on Industrial Electronics}, 
  title= {$ H^\infty$ Control of the Neutral Point in Four-Wire Three-Phase DC–AC Converters}, 
  year={2006},
  volume={53},
  number={5},
  pages={1594-1602},
  doi={10.1109/TIE.2006.882014}}

@article{shayestehfard2015modified,
  author  = {Shayestehfard, Alireza and
             Mekhilef, Saad and
             Mokhlis, Hazlie},
  title   = {Modified scalar discontinuous pulse-width modulation
             method for two-level three-wire voltage source
             inverters under unbalanced and distorted conditions},
  journal = {IET Power Electronics},
  volume  = {8},
  number  = {8},
  pages   = {1339--1348},
  year    = {2015},
  month   = aug,
  doi     = {10.1049/iet-pel.2014.0590}
}

@article{rocabert2012control,
  author  = {Rocabert, Joan and Luna, Alvaro and
             Blaabjerg, Frede and Rodriguez, Pedro},
  title   = {Control of Power Converters in {AC} Microgrids},
  journal = {IEEE Transactions on Power Electronics},
  year    = {2012},
  volume  = {27},
  number  = {11},
  pages   = {4734--4749},
  doi     = {10.1109/TPEL.2012.2199334}
}

@article{liang2009increasing,
  author  = {Liang, Jun and Green, Tim C. and
             Feng, Chunmei and Weiss, George},
  title   = {Increasing Voltage Utilization in Split-Link,
             Four-Wire Inverters},
  journal = {IEEE Transactions on Power Electronics},
  year    = {2009},
  volume  = {24},
  number  = {6},
  pages   = {1562--1569},
  doi     = {10.1109/TPEL.2009.2013351}
}

@article{dai2008three,
  author  = {Dai, Min and Marwali, Mohammad Nanda and
             Jung, Jin-Woo and Keyhani, Ali},
  title   = {A Three-Phase Four-Wire Inverter Control Technique
             for a Single Distributed Generation Unit in Island Mode},
  journal = {IEEE Transactions on Power Electronics},
  year    = {2008},
  volume  = {23},
  number  = {1},
  pages   = {322--331},
  doi     = {10.1109/TPEL.2007.911816}
}
\end{document}